\documentclass[intlimits,twoside,a4paper]{article}
\usepackage[cp1251]{inputenc}
\usepackage[eqsecnum]{cmpj3}
\usepackage[export]{adjustbox}
\articletype{Regular article}

\usepackage{amsmath}
\usepackage{tabularx}
\makeatletter

\NewDocumentCommand{\InlineEquation}{om}{%
	\begingroup
	\refstepcounter{equation}%
	\relpenalty=10000 %
	\binoppenalty=10000 %
	\ensuremath{%
		 \displaystyle 
		\IfNoValueF{#1}{\label{#1}}
		#2%
	}%
	\hfill\@eqnnum
	\endgroup
}
\makeatother

\usepackage[dvipsnames]{xcolor} 
\usepackage{fontawesome}

\usepackage{amsmath}

\DeclareMathOperator{\arccosh}{arccosh}
\newcommand{\bea}{\begin{eqnarray}}
\newcommand{\eea}{\end{eqnarray}}
\newcommand{\be}{\begin{equation}}
\newcommand{\ee}{\end{equation}}
\newcommand{\eps}{\varepsilon}

\title[Polarization switching in methylphenyltetrazole]%
{Polarization switching in antiferroelectric methylphenyltetrazole:  two-particle cluster approximation}
\author[A. P. Moina]{A. P. Moina\orcid{0000-0002-2170-2445}\refaddr{label1}\thanks{Corresponding author: \email{alla@icmp.lviv.ua}.}
	}
\addresses{
	\addr{label1}Yukhnovskii Institute for Condensed Matter Physics, 1 Svientsitskii St., 79011 Lviv, Ukraine
}

\Keywords{phenyltetrazole, antiferroelectric, electric field, switching, short-range correlations, hydrogen bond}

\begin{document}

\maketitle

\begin{abstract}
The two-particle cluster approximation is applied for the short-range interactions in the pseudospin model, previously proposed  for description of spontaneous ordering and polarization switching in a novel antiferroelectric methylphenyltetrazole crystal. A detailed comparison of the analytical and numerical findings with those obtained previously within the mean field approximation is performed. The topology of the $T$-$E_a$  phase diagram remains the same and typical for the Ising-like antiferroelectric systems.  It is shown that the best fit to the available experimental data is obtained if most
of the intrasublattice interactions are attributed to the short-range correlations
between the nearest neighbours. 

\printkeywords

\end{abstract}




\section{Introduction}

There is currently much interest \cite{Horiuchi:2025,Seyedraoufi:2024,Horiuchi:2020} in search for lead-free organic antiferroelectric (AFE) systems as promising  candidates for various applications, like high-energy-storage capacitors, whose work is based on the processes of energy accumulation and release during the electric field induced switching between the AFE and the ferroelectric (FE) phase.

It has been recently discovered  \cite{Horiuchi:2023} that 
5-(4-methylphenyl)-1\textit{H}-tetrazole (MPHTZ), an organic crystal of the 5-phenyl-1\textit{H}-tetrazole (PHTZ) family, exhibits  long-range AFE ordering.  It is a uniaxial  AFE, with the ordered phase stable at least up to 410~K.
As such, in external electric field MPHTZ undergoes the mentioned polarization switching, revealed as a classical double $P$-$E$ hysteresis loop \cite{Horiuchi:2023}: rotation of a sublattice polarization by 180$^\circ$ and the resulting transition between the AFE and FE phases. 

\begin{figure}[hbt]
	\centerline{
		\includegraphics[width=0.4\columnwidth,valign=c]{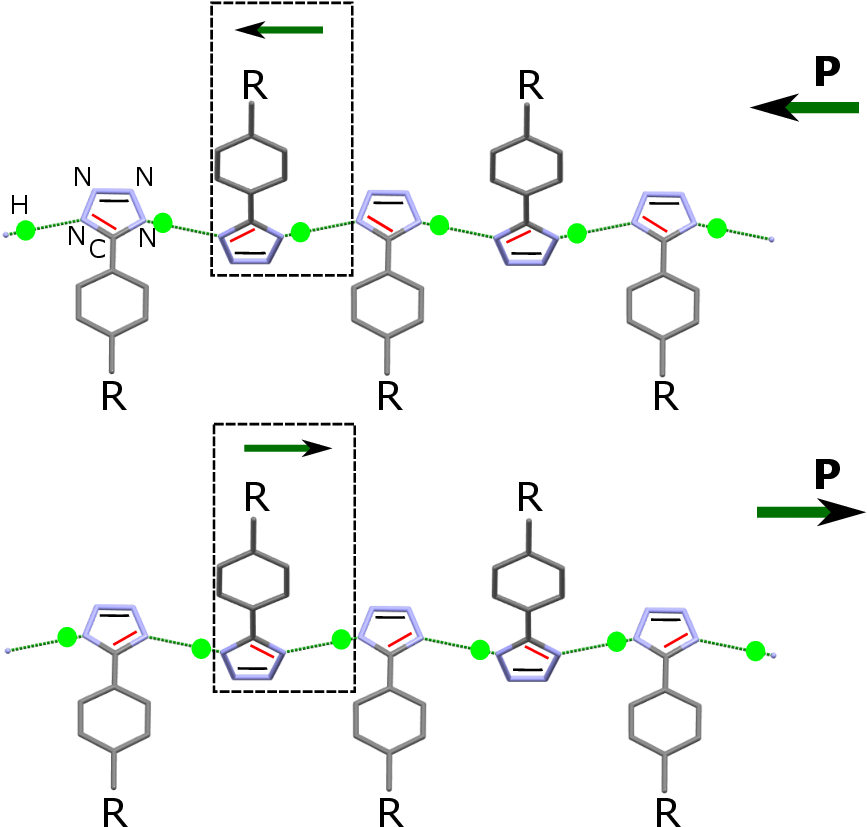} \hspace{4ex}		
		\includegraphics[width=0.4\columnwidth,valign=c]{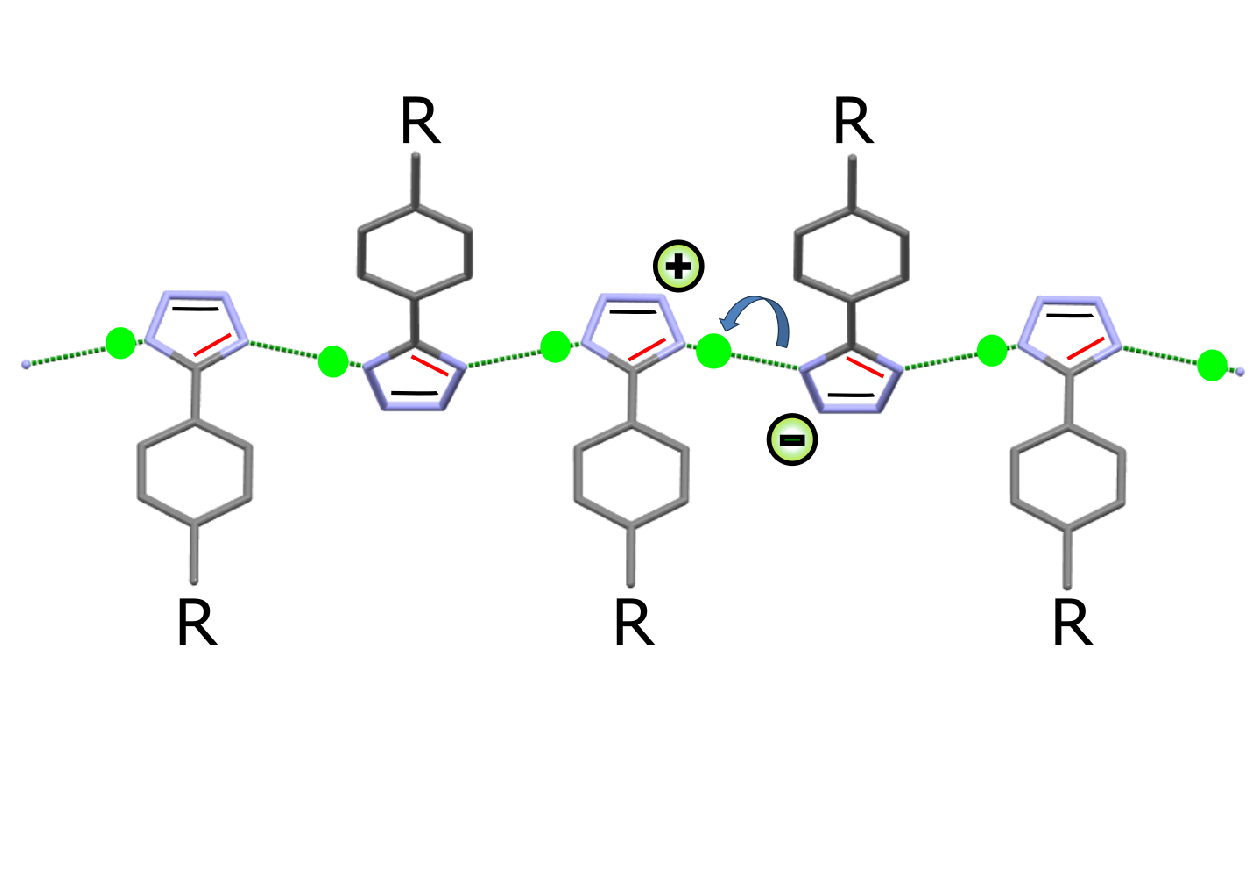}	
		}
	\caption{(left) Two fully ordered hydrogen bonded MPHTZ chains with opposite polarizations.  R = CH$_3$. Switchable and non-switchable $\pi$-bonds of tetrazole groups are shown in red and black, respectively. The dashed rectangles outline the unit that will be treated as a switchable dipole in the used model (see next Section). (right) An ordered chain with one proton displaced, creating two charged defects. Electronic redistribution in the involved charged groups is not shown. } \label{PHTZ-chain}
\end{figure}

The crystalline structure of MPHTZ is formed by quasi-one-dimensional chains of hydrogen bonded pentagonal heterocyclic tetrazole (CN$_4$) groups, as shown in fig.~\ref{PHTZ-chain}. MPHTZ is a correlated proton-$\pi$-electron system (a system with proton tautomerism).  Protons of the NH$\cdots$N hydrogen bonds move in double-well potentials. The positions of switchable double electron bonds (the $\pi$-bonds between one of the two N--C pairs of each tetrazole group) and the directions of the dipoles associated with each molecule are determined by the positions of the protons on the linking hydrogen bonds. As illustrated in fig.~\ref{PHTZ-chain}, the relocation of each proton to the other site along each hydrogen bond switches the $\pi$-bonds to the other N--C pairs in the groups, as well as flips all dipoles and the  chain polarization.  


Due to the apparent bistability of the proton-associated dipoles in the systems with proton tautomerism, the theoretical model description of the phase transitions and polarization switching  in them is often based \cite{Moina:2021,Moina:2021:2,Moina:2020,Moina:2025,Moina:2023} on a certain version of the pseudospin-1/2 proton ordering model. 
Recently, a simple two-sublattice Ising-type model has been proposed \cite{Moina:2025} for  MPHTZ. It
reproduces the essential features of the structure and type of ordering in a real crystal and involves as few fitting parameters as possible. 

The calculations were performed within the mean field approximation (MFA) and yielded more or less adequate description of the available \cite{Horiuchi:2023} experimental data. The fitting found that the mean field $J_{11}$ associated with the interactions within the same subllatice is about 20 times larger than the field $J_{12}$ associated with the interactions between the pseudospins from different sublattices. The structural data indicate, however, that such a huge difference cannot be attributed to mere shorter distances between the pseudospins within the same sublattice.

The rather obvious explanation is that unlike $J_{12}$, the field $J_{11}$ includes the interactions between the nearest neighbours along the same chain. Those are of a different, short-range configurational nature, as opposed to the long-range interactions, which are expected to be the dipole-dipole ones, possibly with a lattice-mediated contribution. When only the nearest neighbour coupling is present, the interaction constant for it determines the energy needed to overturn one pseudospin in an otherwise fully ordered chain of pseudospins. As illustrated in fig.~\ref{PHTZ-chain}, when the chain is formed by H-bonded molecular groups, one displaced proton (the overturned pseudospin) creates two \textit{charged} defects. Some redistribution of electronic density within the involved tetrazole rings towards more symmetrical configurations also must occur. The energy associated with charged configurations has been found to exceed, by one to three orders of magnitude, the energy of the long-range interactions in many other hydrogen bonded ferroics with the H-bond networks of different dimensionalities, like the KH$_2$PO$_4$ family \cite{Vaks:1975,Stasyuk:1999,Levitskii:2001},  squaric acid \cite{Moina:2021,Moina:2021:2,Moina:2020,Moina:2023}, CsH$_2$PO$_4$ \cite{Vdovych:2020},  PbHPO$_4$ and PbHAsO$_4$ \cite{Zachek:2014}, as well as GPI \cite{Zachek:2017}. 

Therefore, it is reasonable to assume that in MPHTZ the short-range configurational correlations are likewise much stronger that the long-range ones, and that most of the intrasubllatice mean field $J_{11}$ should be attributed to the interactions between the nearest pseudospins along the same chain. It means that the most essential interactions of the model can be taken into account exactly: the two-particle cluster approximation (TPCA) will be used for them, which is known \cite{Havlin:1979} to be exact for a one-dimensional case and has been used successfully for description of quasi-one-dimensional ferroelectrics \cite{Vdovych:2020,Zachek:2014,Zachek:2017}.

The goal of the present paper is to compare the spontaneous ordering in the MPHTZ antiferroelectric and the field-induced polarization switching in it, predicted by the TPCA and by the MFA.
Using the pseudospin model of \cite{Moina:2025}, we separate the short-range interactions from the all intrasubllatice interactions and  apply the two-particle cluster approximation for them, while still using the MFA for the intersublattice and remaining intrasublattice  interactions. The magnitude of the short-range interactions is estimated by fitting the theory to the available experimental data for the dependence of polarization on the external electric field during the switching to the FE phase.

\section{The Model}
\begin{figure*}[hbt]
	\centerline{\includegraphics[width=0.25\columnwidth,valign=c]{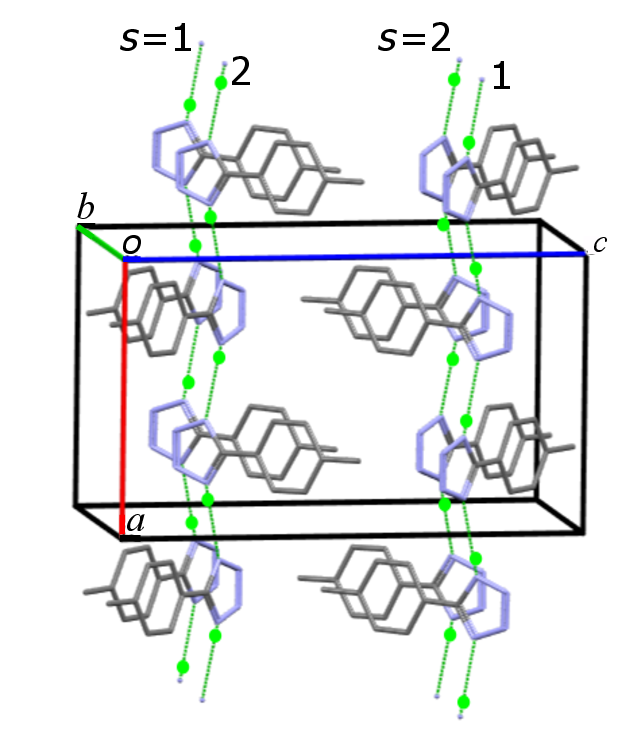}		\hspace{5ex}
		\includegraphics[width=0.38\columnwidth,valign=c]{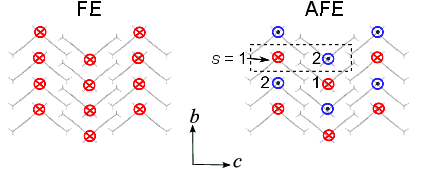}
				\hspace{5ex}
		\includegraphics[width=0.23\columnwidth,valign=c]{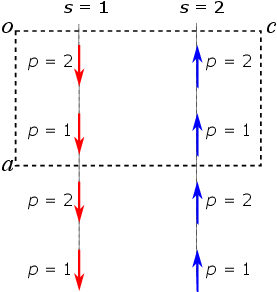}
	}
	\caption{(left) Crystal structure of MPHTZ in the AFE configuration (AFE-I in terms used in \cite{Horiuchi:2023,Moina:2025}), visualized \cite{Mercury} using the X-ray data of Ref.~\cite{Horiuchi:2023}. Hydrogen bonds, linking the tetrazole groups, are shown in green; the other hydrogen atoms are hidden for clarity; $s=1,~2$  are the indexes of the sublattices. The off-center displacements of protons along the bonds are exaggerated.  (center)  FE and AFE configurations of MPHTZ (drawn after Ref.~\cite{Horiuchi:2023}). Polarizations in each chain are parallel to the $a$ axis and perpendicular to the plane of the figure. The dashed rectangle outlines the cell of the model. (right) A different projection of the unit cell of the model, containing two chains of the sublattices $s=1,2$ and two pseudospins $p=1,2$ in each of the chains. The AFE configuration is shown.
	} \label{MPHTZ-struct}
\end{figure*}

The orthorhombic (space group $Pbca$) crystal structure of MPHTZ crystals is shown in fig.~\ref{MPHTZ-struct}. The chains of hydrogen bonded tetrazole groups are all parallel to the $a$-axis. It appears that there is a FE ordering within each chain and an AFE ordering of polarizations of different
chains, alternating in a checkerboard manner \cite{Horiuchi:2023}.

The model is naturally chosen to consist of going along the $a$ axis chains of dipoles. Each effective dipole is associated with a tetrazole group and the proton, moving in the two-well potential on the hydrogen bond attached to the rightmost (along the $a$ axis) N atom of the group. The dipole moment is formed  by ionic displacements and by the switchable $\pi$-bond of the group. When the proton relocates from one equilibrium site on the hydrogen bond to the other, the entire dipole flips by 180$^\circ$.

Due to the obvious bistability of each ordering element of the model, the pseudospin formalism is used for the calculations. Motion of a proton is described by an Ising pseudospin, whose two eigenvalues $\sigma=\pm 1$ are assigned to the two equilibrium proton sites  on the bond. The system is divided into two sublattices\footnote{For the sake of generality, in \cite{Moina:2025} the four-sublattice model with four nonequivalent  chains in each cell was proposed, which  at the proper choice of the interaction parameters is reduced to two-sublattice versions  that would describe different types of the sublattice alternation (see also \cite{Horiuchi:2023}).  However, according to the DFT calculations \cite{Horiuchi:2023}, the configuration where the directions of the chain polarizations alternate in a checkerboard manner (configuration AFE-I \cite{Horiuchi:2023,Moina:2025}), has the lowest energy. We shall use here the model already reduced to the two-sublattice version, describing this type of alternation.
}, as depicted in fig.~\ref{MPHTZ-struct}.

The model Hamiltonian of \cite{Moina:2025} included pairwise interactions between the dipoles, described by the parameters $J$, as well as the energy of their interactions with the longitudinal electric field $E_a$, expected to flip the sublattice polarization and induce the transition to the FE state. From these pairwise interactions we separate the short-range interactions between the nearest neighbours, which will be described by the parameter $w$, and write down the pseudospin Hamiltonian in the following form
\begin{equation}
\label{MPHTZ-H}
H=-\frac12\sum_{s,s'=1}^2{\sum_{ff'}}J_{sf \atop s'f'}\frac{\sigma_{sf}}2\frac{\sigma_{s'f'}}2 
-\mu_aE_a \sum_{s=1}^2\sum_{f} \frac{\sigma_{sf}}2 
- 2w\sum_{s=1}^2\sum_{f} \frac{\sigma_{sf}}2\frac{\sigma_{sf+1}}2.
\end{equation}
The summations go over the two sublattices ($s, s'=1,2$) and sites $f, f'$ belonging to the sublattice $s$ or $s'$ respectively. The combined index $f=(q,p)$ includes the unit cell index $q$, as well the index of the site $p=1,2$, belonging to the $s$-th chain in this cell. The notation $sf+1$ means the nearest neighbour to the site $sf$ along the same chain.  The unit cell of the model (half of the crystal unit cell) is a section of two neighbouring chains belonging to the sublattices 1 and 2, which contains four pseudospins: two from each of the two chains (see fig.~\ref{MPHTZ-struct}).

The mean field approximation is applied to the first term of the Hamiltonian; after that
\begin{equation}
H= NH_0-\sum_{s=1}^2\sum_{f} h_s \frac{\sigma_{sf}}2 -2 w\sum_{s=1}^2\sum_{f} \frac{\sigma_{sf}}2\frac{\sigma_{sf+1}}2,
\label{MPHTZ-MFA}
\end{equation}
where $N$ is the total number of dipoles in each sublattice;
\[
H_0=\frac18[J_{11}\eta_1^2+2J_{12}\eta_1\eta_2 +J_{11}\eta_2^2],
\]
whereas
\begin{equation}
 h_{1}=\frac{J_{11}\eta_1+J_{12}\eta_2}{2}+\mu_aE_a, \quad
h_{2}=\frac{J_{12}\eta_1+J_{11}\eta_2}{2}+\mu_aE_a
	\label{MPHTZ-h}
\end{equation}
are the mean fields acting on the pseudospins of the sublattices 1 and 2, respectively. 
The intra- and intersublattice long-range interaction constants $J_{ss'}$
\begin{equation}
	J_{11}={\sum_{ f'\in 1 }}J_{ 1f \atop 1 f'}=
	\sum_{ f'\in 2}J_{ 2f \atop 2 f'},\qquad
	J_{12}=\sum_{ f'\in 2}J_{1f \atop 2f'}=
	\sum_{ f'\in 1}J_{2f \atop 1 f'}
\end{equation}
represent the total action exerted on each given pseudospin of sublattice $s$ by all pseudospins of sublattice $s'$ via the long-range interactions, excluding the interaction between nearest neighbours. 
(Note the change of notations as compared to \cite{Moina:2025}: $2J_{12}\to J_{12}$.)
The values of $J_{11}>0$ and $J_{12}<0$ will be chosen to ensure FE ordering and absence of modulation within each separate sublattice, and AFE ordering of different sublattices.  In this case there are two distinct order parameters: the average values of pseudospins in each of the two sublattices, $\eta_1=\langle \sigma_{1f} \rangle$ and $\eta_2=\langle \sigma_{2f} \rangle$, with  $\eta_1=-\eta_2$ at $E_a=0$ and $\eta_1=\eta_2$ in the field-induced FE phase.
As usual, $\eta_A=(\eta_1-\eta_2)/2$ and $\eta_F=(\eta_1+\eta_2)/2$ can be considered as auxiliary AFE and FE order parameters, respectively.

For the Hamiltionian (\ref{MPHTZ-MFA}) we shall use the two-particle cluster approximation. The chains are divided into clusters of two neighbouring pseudospins each:  the clusters are just the sections of the chains within each unit cell. The short-range interactions between the two pseudospins within each cluster are taken into account explicitly, whereas to take into account the influence of the other nearest neighbours from outside of the cluster we introduce effective cluster fields $\Delta_s$. The thermodynamic potential in this approximation can be written as (we use the full notations $(q,p)$ here instead of the combined index $f$)
\begin{equation}
	G= NH_0 -\frac1\beta\sum_{q}\sum_{s=1}^2\left\{\ln\textrm{Sp} \exp[-\beta H_{sq}^{(2)}] - 
	\ln\textrm{Sp} \exp[-\beta H_{sq1}^{(1)}] - \ln\textrm{Sp} \exp[-\beta H_{sq2}^{(1)}]\right\},
\end{equation}
where $\beta=(k_{\textrm B}T)^{-1}$, the first summation goes over all unit cells of the model, whereas
\begin{equation}
	H_{sq}^{(2)}=-2w\frac{\sigma_{sq1}}2\frac{\sigma_{sq2}}2- (h_s+\Delta_s)\left(\frac{\sigma_{sq1}}2+\frac{\sigma_{sq2}}2\right)
\end{equation}
and
\begin{equation}
	H_{sqp}^{(1)}=-(h_s+2\Delta_s)\frac{\sigma_{sqp}}2
\end{equation}
are the two and one particle cluster Hamiltonians, respectively.
The effective cluster fields $\Delta_s$ are determined  by minimization of the obtained thermodynamic potential. After that, $G$ (normalized per unit cell of the model) can be 
written as 
\begin{equation}
	\label{gTPCA}
	g=2H_0-\frac1\beta\left[2\ln(\cosh y_1+a)+ 2\ln(\cosh y_2+a)+ \ln(1-\eta_1^2)+ \ln(1-\eta_2^2)\right],
\end{equation}
where
\begin{equation}
	\label{ys}
	y_1=\frac12\ln\frac{1+\eta_1}{1-\eta_1} + \beta \frac{J_{11}\eta_1+J_{12}\eta_2}4+\frac{\beta\mu_aE_a} {2},\quad
	y_2=\frac12\ln\frac{1+\eta_2}{1-\eta_2} + \beta \frac{J_{12}\eta_1+J_{11}\eta_2}4+\frac{\beta\mu_aE_a} {2},
\end{equation}
and \[a=\exp(-w/T). \]
 

Minimizing $g$ with respect to the order parameters $\eta_1$ and $\eta_2$, we obtain the following equations for them
\begin{equation}
	\label{ordpareqTPCA}
	\eta_s=\frac{\sinh y_s}{a+\cosh y_s}.
\end{equation}
It is expected, considering similar calculations for various quasi-one-dimensional H-bonded ferroelectrics \cite{Vdovych:2020,Zachek:2014,Zachek:2017}, that 
$w\gg T$ for the temperature range of interest, hence $a$ is small.
It is convenient therefore to find $y_s$ from Eqs.~(\ref{ordpareqTPCA}) in a linear over $a$ approximation
\begin{equation}
	\label{ysapprox}
y_s = \arccosh\frac{a\eta_s^2+\sqrt{1-\eta_s^2}}{1-\eta_s^2},
\end{equation}
and, using Eq.~(\ref{ys}), present Eqs.~(\ref{ordpareqTPCA}) in the form that does not involve hyperbolic functions
\begin{equation}
	\label{nohyperbolic}
	\frac{a\eta_{1,2}}{\sqrt{1-\eta_{1,2}^2}}=\beta \frac{J_{11}\eta_{1,2}+J_{12}\eta_{2,1}}{4}+\frac{\beta\mu_aE_a}{2}.
\end{equation}
From it we immediately obtain an equation
\begin{equation}\label{temp1}\frac{a}{\sqrt{1-\eta_0^2}}=\frac{T_{\textrm N0}}{T}\end{equation}
and  an approximate explicit expression
 \begin{equation}
 	\label{eta0TPCA}
 	\eta_0=\sqrt{1-\left(\frac{aT}{T_{\textrm N0}}\right)^2}
 \end{equation}
 for the spontaneous order parameter
$\eta_0\equiv\eta_1=-\eta_2$ for $E_a=0$. Here 
\[T_{\textrm N0}=\frac{J_{11}-J_{12}}{4k_{\textrm B}}.\]

 For illustrative purposes, the  main formulas describing the system behavior at zero bias field, as well the parameters of the $T$-$E_a$ phase diagram, obtained hereafter within the TPCA, are summarized in Table~\ref{juxtaposition}, juxtaposed with the analogous results obtained in \cite{Moina:2025,Bidaux:1967} within the MFA.
 
The phase transition from AFE to paraelectric phase at zero bias field is expected to be of the second order.  	
To find the transition temperature $T_{\textrm N}$ we assume that a hypothetical staggered field $E_{st}$ is applied, so  $y_1\to y_1 +\beta\mu_{st}E_{st}$ and $y_2\to y_2 -\beta\mu_{st}E_{st}$.
The linear response  of $\eta_A$ to $E_{st}$ diverges at the transition temperature, for which Eq.~(\ref{TNTPCA}) is obtained. As one can see, it is exponentially dependent on the short-range interaction parameter $w$ and reduces to the expression for $T_{\textrm N}$ obtained within the MFA, Eq.~(\ref{TN}), in the limit $w\to 0$.

By expanding Eq.~(\ref{temp1}) near $T_{\textrm N}$ and $\eta_0=0$ and Eq.~(\ref{eta0TPCA}) near $\eta_0=1$, we derive the
 approximations for the order parameter in the vicinity of the transition point, Eq.~(\ref{sqrtTPCA}), and at low temperatures,   Eq.~(\ref{etaapproxsatTPCA}). The obtained $\sqrt{T_{\textrm N}-T}$ and exponential laws are qualitatively similar to those predicted by the MFA  (Eqs.~(\ref{sqrt}) and (\ref{etaapproxsat})),  albeit with essentially different prefactors and the exponents.

The expression for the crystal net polarization
$P_a=-v^{-1}\frac{\partial g}{\partial E_a}$
is the same in MFA and in TPCA 
\begin{equation}
	P_{a}=\frac{\mu_a}{v}(\eta_1+\eta_2)
	, 
\end{equation}
where $v=784$~\AA$^3$ is the crystal volume per four formula units \cite{Horiuchi:2023}. 
Differentiating the polarization with taking into account Eqs.~(\ref{ordpareqTPCA}), we obtain the TPCA expression for the dielectric permittivity of the system for zero bias field
	$\eps_a=\eps_0^{-1}\frac{d P_a}{d E_a}
$, Eq.~(\ref{epsTPCA}). Here
$\eps_0$ is the dielectric permittivity of a free space.

Unlike the MFA, the TPCA does not predict the Curie-Weiss behaviour of the permittivity even in the paraelectric phase. Its decrease with increasing temperature above the transition is much slower, as [see Eq.~(\ref{epsTPCA})]
\begin{equation}\eps_a\sim[T\exp(-w/T)-T_{\textrm CW}]^{-1}
\label{CW_TPCA}\end{equation}
in the TPCA vs
\begin{equation}\eps_a\sim (T-T_{\textrm CW})^{-1}\label{CW_MFA}\end{equation}
in the MFA (see Eq.~(\ref{epsMFA})). Here
\[T_{\textrm CW}=\frac{J_{11}+J_{12}}{4k_{\textrm B}}.\]

Exploring the switching from AFE to FE phase by the electric field $E_a$, we may expect a similar behavior to the one predicted by the MFA \cite{Bidaux:1967,Moina:2025}: switching as the phase transition of the first order  at low temperatures and of the second order at higher temperatures, with the regions separated by a tricritical point. Since in the present approach the MFA is still used for the long-range interactions, it is possible that the tricritical point will be split into a system of a critical end point and a bicritical end point: an artifact (see \cite{Plascak:2003} and references therein) of the MFA that can take place in several Ising-like systems in some domains of the model parameters, in particular, for a certain range of the ratios between competing intersublattice and intrasublattice mean fields \cite{Bidaux:1967,Kincaid:1975}.

\begin{figure}[hbt]
	\centerline{
		\includegraphics[height=0.26\textwidth]{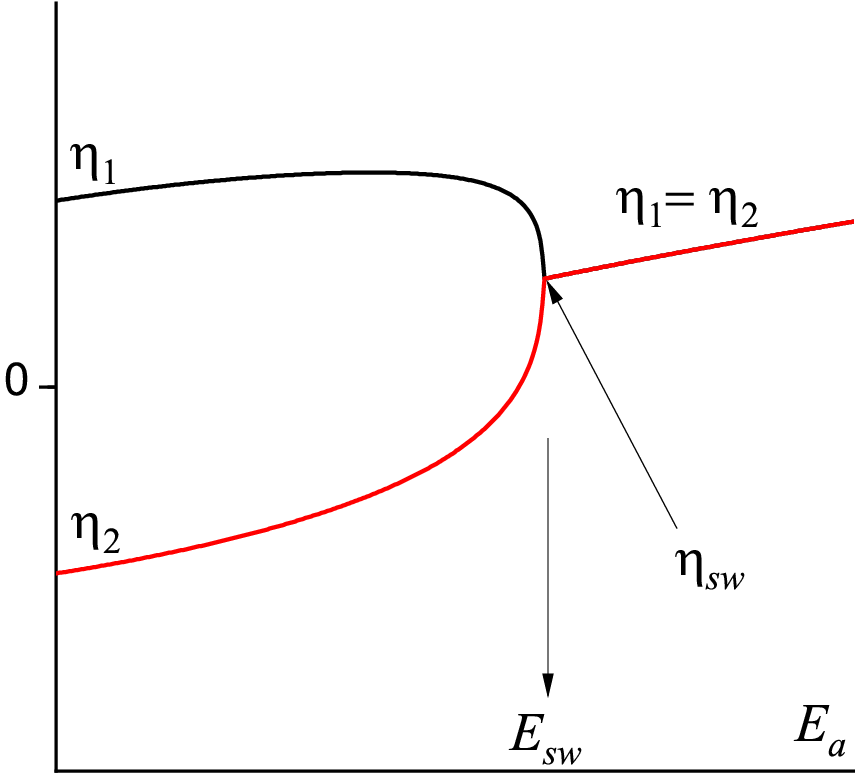}
	
	}
	\caption{Schematic dependences of the order parameters $\eta_1$ and $\eta_2$ on the external field at the AFE to FE switching as a second order phase transition. } \label{genericswitching}
\end{figure}

To determine the values of the switching bias fields $E_{sw}$, when the switching is a second order phase transition, we use the method described above for finding $T_{\textrm N}$. We assume that the hypothetical staggered field $E_{st}$ is applied simultaneously with the bias field $E_a$. From the condition that 
linear response  of $\eta_A$ to $E_{st}$ should diverge,  we find that at the switching point \begin{equation}
	\label{responsezero}
(a+\cosh y_{sw})^2=(1+a\cosh y_{sw})\left[\frac{1}{1-\eta_{sw}^2}+\frac{T_{\textrm N0}}{T}\right],\end{equation}
where  for $y_{sw}=y_1 =y_2$ we shall use the linear over $a$ approximate expression (\ref{ysapprox}) at $\eta_1=\eta_2=\eta_{sw}$ and $E_a=E_{sw}$ (see fig.~\ref{genericswitching} for a qualitative illustration of the expected behaviour of $\eta_1$ and $\eta_2$). 

Solving Eq.~(\ref{responsezero}), we find  $\eta_{sw}$, Eq.~(\ref{etaswTPCA}), and then substituting the solution into Eq.~(\ref{nohyperbolic}), we obtain the switching field
$E_{sw}$ as a function of temperature, Eq.~(\ref{TPCA-esw}).   The same expression for $E_{sw}$ but with a  different $\eta_{sw}$, given by (\ref{etaswMFA}), can be derived within the MFA, if one expands the general formula for $E_{sw}$ \cite{Moina:2025} up to the cubic term in $\eta_{sw}$.  Eq.~(\ref{TPCA-esw}) has an obvious physical meaning: the stronger is the coupling between the sublattices, the larger field is required to switch the polarization in one of them.  At $T_{\textrm N}$ both $E_{sw}$ and $\eta_{sw}$ vanish (there is no spontaneous sublattice polarization to be switched, so the external field simply induces non-zero net polarization), and Eq.~(\ref{responsezero}) transforms into the equation for the N\'{e}el temperature
(\ref{TNTPCA}).


To find the temperature of the potential tricritical point $(T^*,E_a^*)$, the existence of which must be confirmed numerically, we use the fact that it would be the terminating point of the line of the second order transitions, hence in it
the response of $\eta_A$ to the staggered field $E_{st}$ would diverge, and the expression (\ref{etaswTPCA}) would hold. On the other hand, the response of $\eta_F$ to the external bias field $E_{a}$ also should diverge at this temperature. To find $T^*$ we rewrite Eqs.~(\ref{nohyperbolic}) in terms of the auxiliary order parameters $\eta_F$ and $\eta_A$. These equations are then expanded at $T^*$ near
$E_a^*$ over the deviations of $E_a$, $\eta_F$, and $\eta_A$ from their values at the tricritical point
\[
E_a=E_a^*+\Delta E_a, \quad \eta_F = \eta_{sw} + \Delta \eta_F,\quad 
\eta_A=\Delta \eta_A,
\] 
so that $E_a$, $\eta_F$, $\eta_A$ would correspond to a certain point below the transition, i.e. to the AFE phase. We retain the linear terms in $\Delta E_a<0$, $\Delta \eta_F<0$, and up to cubic terms in $\Delta\eta_A$. Solving the obtained equations we find that
\[(\Delta\eta_A)^2=-\frac{6\eta_{sw}(1-\eta_{sw}^2)}{1+4\eta_{sw}^2}\Delta\eta_F,\]
as well as an equation, Eq.~(\ref{TPCA-tri}), for the tricritical temperature $T^*$, at which
$\Delta\eta_F/\Delta E_a\to \infty$. Obviously, this equation makes sense only at $-J_{12}<9J_{11}$. At $w= 0$ and small $J_{12}/J_{11}$ ratio,
it transforms into the expression for $T^*$ (\ref{MFA-tri}), derived within the MFA.

No attempt was made to find an analytical dependence of $E_{sw}$ on temperature for the first order phase transitions. In \cite{Moina:2025}, however, such a dependence was obtained (see Eq.~(\ref{eswsat})) in the MFA calculations.

\begin{table}[hbt]
	\caption{Comparison of the main results obtained within the MFA \cite{Moina:2025,Bidaux:1967} and within the TPCA. Note the change of notations as compared to \cite{Moina:2025}: $2J_{12}\to J_{12}$. }
	\label{juxtaposition}
\vspace{2ex}
\noindent
	 \begin{tabularx}{\textwidth}{>{\hsize=.45\hsize}X|>{\hsize=.55\hsize}X}
		\hline
	
	\textbf{MFA} & \textbf{TPCA}\\
	\hline
	the transition temperature at zero field: & \\
	\InlineEquation[TN]{T_{\textrm N}=\frac{J_{11}-J_{12}}{4k_{\textrm B}},} &
	\InlineEquation[TNTPCA]{a(T_{\textrm N})T_{\textrm N}=T_{\textrm N0};} \\
	the spontaneous order parameter just below the transition: & \\
	\InlineEquation[sqrt]{\eta_0\simeq\sqrt{3\frac{T_{\textrm N}-T}{T_{\textrm N}}},} & \InlineEquation[sqrtTPCA]{\eta_0\simeq\sqrt{\left(2+\frac{2w}{T_{\textrm N}}\right)\frac{T_{\textrm N}-T}{T_{\textrm N}}};}\\
	and at low temperatures, approaching saturation: & \\
	\InlineEquation[etaapproxsat]{\eta_0\simeq1-2\exp\left(\frac{-2T_{\textrm N}}{T}\right),} & \InlineEquation[etaapproxsatTPCA]{	\eta_0\simeq 1-\frac{T^2}{2T_{\textrm N0}^2}\exp\left(\frac{-2w}{T}\right);} \\
	the dielectric permittivity at zero field & \\
	\InlineEquation[epsMFA]{ \eps_a=\frac{\beta\mu_a^2}{\eps_0v}\frac1{\widebar{\varphi}},} &
	\InlineEquation[epsTPCA]{\eps_a=\frac{\beta\mu_a^2}{\eps_0v}\frac{(1+a\cosh{y_0})}{(a+\cosh{y_0})^2-(1+a\cosh{y_0})\varphi};}
	 \\ \hline
the temperature of the tricritical point: \\
		\InlineEquation[MFA-tri]{
	T^*=T_{\textrm N}\left( 1+\frac13\frac {J_{12}}{J_{11}}\right),} & 
		\InlineEquation[TPCA-tri]{	
				a(T^*)T^*=T_{\textrm N0}\left( 1+\frac {2J_{12}}{9J_{11}-J_{12}}\right)^{3/2};}\\ & \\
the switching field for the second order phase transitions (above $T^*$)				& \\
		\InlineEquation[MPHTZ-esw]{
\mu_a E_{sw}\simeq -J_{12}\eta_{sw} -2T_{\textrm N}\eta_{sw}^3,} &
			\InlineEquation[TPCA-esw]{
\mu_a E_{sw}\simeq -J_{12}\eta_{sw}-2T_{\textrm N0}\eta_{sw}^3  ,}				\\
	\InlineEquation[etaswMFA]{\eta_{sw} = \sqrt{1-\frac{T}{T_{\textrm N}}} ,}
	&
	\InlineEquation[etaswTPCA]{\eta_{sw} = \sqrt{1-\left(\frac{aT}{T_{\textrm N0}}\right)^{2/3}} ;} \\ &\\
and for the first  order phase transitions (below $T^*$) &\\
			\InlineEquation[eswsat]{\mu_a E_{sw}=-\frac{J_{12}\eta_0}2.} & 
						
			\\
			&\\
			\hline
\end{tabularx}

\end{table}
\noindent In Table~\ref{juxtaposition} the following notations are introduced:
 \[y_0=\frac12\ln\frac{1+\eta_0}{1-\eta_0}+\frac{T_{\textrm N0}}T\eta_0,\quad
 \widebar\varphi = 	\frac{1}{1-\eta_0^2}-\frac{T_{\textrm CW}}{T},\quad \varphi= \frac{1}{1-\eta_0^2}+\frac{T_{\textrm CW}}{T}
 .\]

\section{Calculations}

The temperature and field dependent equilibrium values of the order parameters for MPHTZ are found by direct minimization of the thermodynamic potential (\ref{gTPCA}) and required to obey Eqs.~(\ref{ordpareqTPCA}).
The fitting procedure  is complicated by a severe deficit of experimental data, like a temperature curve of the permittivity, often available for AFE crystals. The chosen values of the fitting parameters are only preliminary and must be adjusted when additional data arrive.
That said, the fitting for  the TPCA calculations is similar to that for the MFA \cite{Moina:2025}, although the TPCA has one new extra parameter: the short-range interaction constant $w$.

The actual transition (N\'{e}el) temperature $T_{\textrm N}$ of MPHTZ is not known: the DSC experiments  \cite{Horiuchi:2023} have only established that the ordered phase is stable at least up to 410~K.
In the previous MFA calculations \cite{Moina:2025} $T_{\textrm N}$ was arbitrarily set to 421~K, just above the explored temperature range, and the model parameters were chosen accordingly. In the present TPCA calculations we also assume that $T_{\textrm N}=421$~K. Hence, the value of $w$ can be determined from Eq.~(\ref{TNTPCA}), for any given values of  $J_{11}$ and $J_{12}$.

We must set $J_{11}>0$ and $J_{12}<0$ to ensure parallel orientation of polarization in the chains within the same sublattice and antiparallel in different sublattices at zero field. Eventually, the values of the dipole moment $\mu_a$, as well as of the interaction constants $J_{11}$ and $J_{12}$, and of $w$ via them as described above, are chosen to fit the experimental \cite{Horiuchi:2023} electric field dependence of net polarization $P_a$ at 300~K, in particular, the polarization curve just below and just above the switching to the FE phase, the saturation value of the polarization, as well as the field of the switching. The best results are obtained if $w$ is sufficiently large.

The adopted values of the model parameters for the TPCA and MFA  \cite{Moina:2025} calculations are given in Table~\ref{parameters}. As one can see, $w\gg J_{11} \simeq |J_{12}|$, that is, most of the intrasublattice correlations should indeed  be attributed to the interactions between the nearest neighboring pseudospins along the same chain. Also, the intrasublattice $J_{11}$ and intersublattice  $J_{12}$ mean fields are of the same order of magnitude, as opposed to $J_{11}$ being more than one order of magnitude larger than $|J_{12}|$ in the MFA calculations only because the $J_{11}$ of the MFA includes also the strong nearest neighbour correlations.

Previously \cite{Moina:2025}, the intersublattice interaction parameter $J_{12}$ was determined  by equating the energy difference between the fully ordered FE  ($\eta_1 \to 1$, $\eta_2\to 1$)  and AFE ($\eta_1 \to 1$, $\eta_2\to -1$) states  found from the model thermodynamic potential to $\Delta E= 1.78$~meV/molecule \cite{Horiuchi:2023}, obtained by the DFT calculations. In the present notations it reads
\begin{equation}
	\label{DFTJ12}
\frac{g^{\textrm{FE}}-g^{\textrm{AFE}}}4=-\frac{J_{12}}4 =\Delta E.\end{equation}
This estimate gave basically the same value of $J_{12}$, as that found by fitting to the experimental $P_a(E_a)$ dependence. 
Within the TPCA Eq.~(\ref{DFTJ12}) holds as well, so the value of $J_{12}$ can be expected to be the same in the TPCA and MFA calculations.  However, the best fit to $P_a(E_a)$ is obtained if $|J_{12}|$ is by about 25\% smaller than that, and this is the value adopted in the present paper.

\begin{table}[htb]
	\caption{Values of the model parameters for MPHTZ, used in calculations. The data for MFA are taken from \cite{Moina:2025}.}
	\label{parameters}
	\vspace{2ex}
	\begin{center}
		\renewcommand{\arraystretch}{0}
		\begin{tabular}{c|cccc}
			\hline
			&$J_{11}/k_{\textrm B}$& $J_{12}/k_{\textrm B}$& $w/k_{\textrm B}$& $\mu_a$\strut\\
			& & (K) & &($10^{-29}\mu$C$\cdot$m) \\
			\hline
			MFA& 1600 &  $-83.2$ &  $-$& 5.0   \strut\\
			TPCA & 20 & $-60.2$ &  1281.7& 4.2 \strut\\
			\hline
			
		\end{tabular}
		\renewcommand{\arraystretch}{1}
	\end{center}
\end{table}

\begin{figure}[hbt]
	\centerline{\includegraphics[width=0.75\columnwidth]{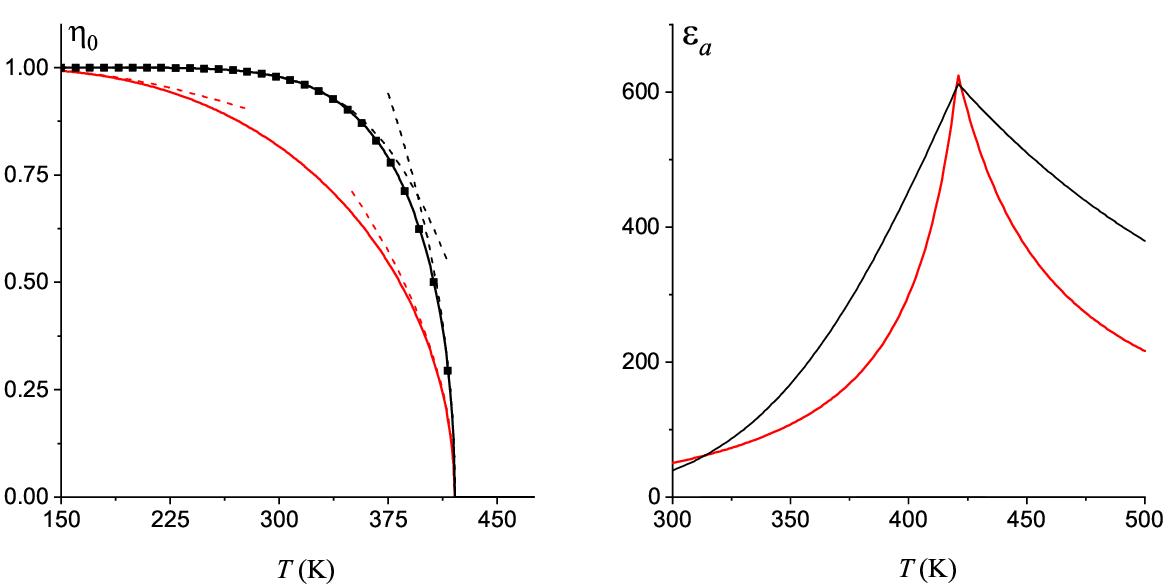}
	}
	\caption{The temperature dependences of the spontaneous order parameter $\eta_0
		$ and dielectric permittivity $\varepsilon_a$, calculated within MFA \cite{Moina:2025} (red solid lines) and TPCA (black solid lines and symbols).  Red and black dashed lines:  $\eta_0$  approximated according to Eqs. (\ref{sqrt}), (\ref{etaapproxsat}) and 
		(\ref{sqrtTPCA}), (\ref{etaapproxsatTPCA}), respectively; $\blacksquare$: $\eta_0$  found from Eq.~(\ref{eta0TPCA}).} \label{MPHTZ-pol-eps}
\end{figure}

The temperature dependences of the spontaneous order parameter $\eta_0$ obtained within the MFA and TPCA are compared in fig.~\ref{MPHTZ-pol-eps}. The phase transition in both cases is of the second order.
At the adopted value of $w \gg  T_{\textrm N}$, the TPCA predicts a much steeper increase of the order parameter  $\eta_0$ below the transition than the MFA.
It directly follows from the $(T_{\textrm N}-T)^{1/2}$ power laws, Eqs. (\ref{sqrtTPCA}) and (\ref{sqrt}), if one compares the prefactors
at $(T_{\textrm N}-T)$. Also $\eta_0$ given by the TPCA remains close to saturation up to much higher temperatures, which is obvious from the exponential laws for $\eta_0$ at low temperatures (\ref{etaapproxsat}) and (\ref{etaapproxsatTPCA}).  One can also see that the approximate solution (\ref{eta0TPCA}) for the order parameter obtained within the TPCA agrees with the result obtained by minimization of the thermodynamic potential (\ref{gTPCA}) perfectly over the entire temperature range. It confirms that the linear over
$a=\exp(-w/T)$ approximation, within which  Eq.~(\ref{eta0TPCA}) was derived, is adequate for the chosen value of $w$.

The permittivity $\eps_a$, which temperature dependence is also shown in fig.~\ref{MPHTZ-pol-eps}, has a finite peak at the transition point. 
The decrease of $\eps_a$ given by the TPCA at moving away from the peak  is much slower than of the permittivity obtained within the MFA, both in the AFE phase and in the parelectric phase as 
indicated by Eqs.~(\ref{CW_TPCA}) and (\ref{CW_MFA}). 


\begin{figure}[hbt]
	\centerline{
		\includegraphics[height=0.35\textwidth]{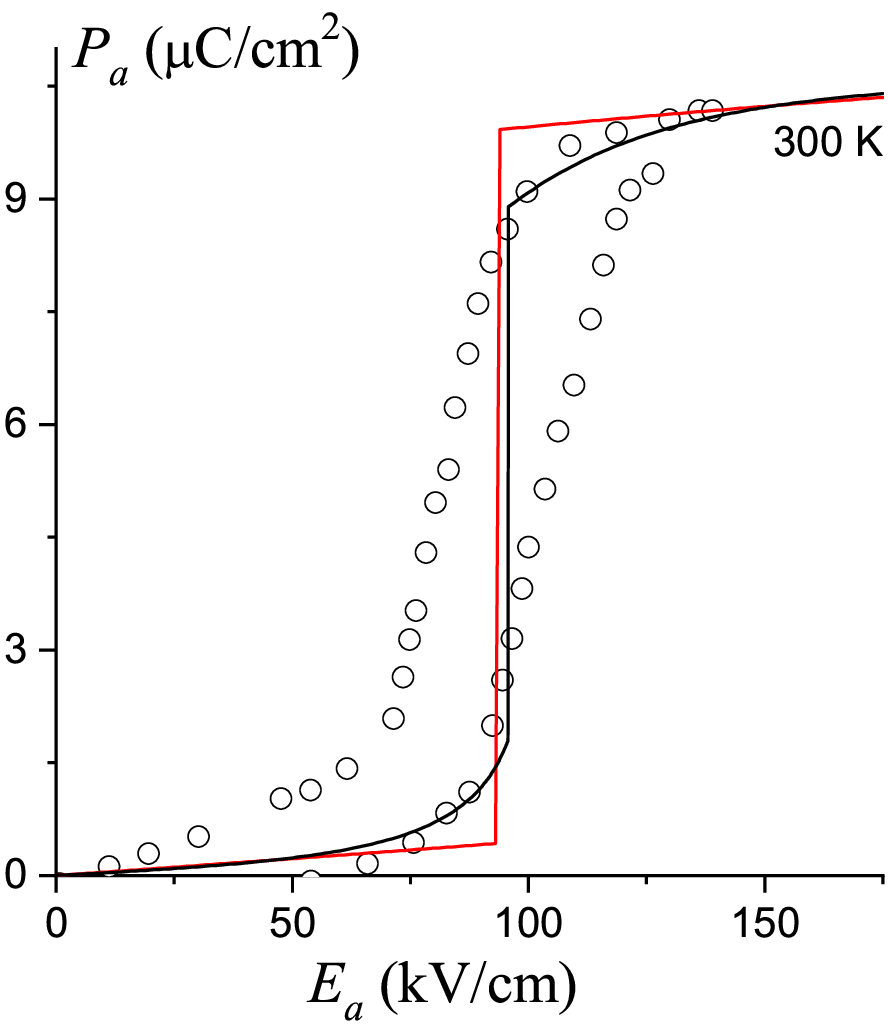}	
		\hspace{6ex}
		\includegraphics[height=0.35\textwidth]{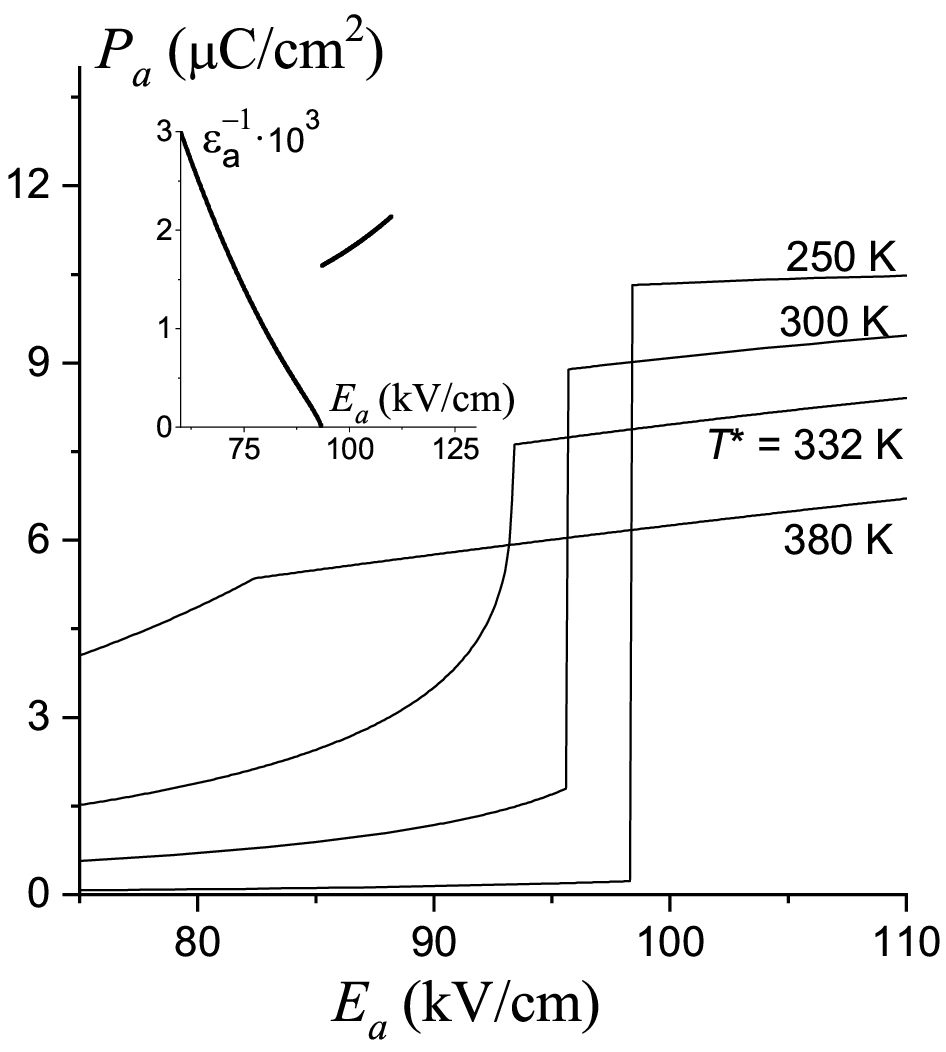}	
	}
	\caption{ Dependences of the net  polarization $P_a$ of MPHTZ on the field $E_a$ at different  temperatures. $P_a$ is calculated within MFA \cite{Moina:2025} (red line) and TPCA (black lines). $\circ$:  experimental data \cite{Horiuchi:2023} for 300~K. Insert: the inverse permittivity $\eps_a^{-1}$ vs the field $E_a$ at 332~K.} \label{MPHTZ-switching}
\end{figure}

As one can see in fig.~\ref{MPHTZ-switching}, at the chosen values of the model parameters with a  sufficiently large $w$, the TPCA yields a significantly better description of the $P_a$ vs $E_a$ curve at the switching to the FE phase than the MFA. In the latter case the switching is just flipping of the sublattice polarization, as indicated by the step-like $P_a(E_a)$ curve, with very small net polarization just below the switching and an already nearly saturated  polarization just above it. The TPCA, on the other hand, correctly reproduces the gradual increase of the net polarization prior to the switching and reaching saturation after it. The calculated polarization jump of 7.2~$\mu$C/cm$^2$ is close to 7.64~$\mu$C/cm$^2$ given by the Berry phase calculations \cite{Horiuchi:2023}.

The changes in the field-induced switching curves with temperature predicted by the TPCA and shown in fig.~\ref{MPHTZ-switching}, right are analogous to those predicted by the MFA theory for small negative $J_{12}/(J_{11}-J_{12})$ ratios \cite{Bidaux:1967,Moina:2025}.
At lower temperatures the switching is a first order phase transition. With increasing temperature the polarization jump decreases, vanishes, and eventually transforms to a bend in the $P_a(E_a)$ curve, so the switching becomes the second order phase transition. At what appears to be the tricritical temperature $T^*$, the polarization curve is continuous, and as seen in the insert, $\eps_a=\eps_0^{-1}(dP_a/dE_a)$ diverges at approaching the transition from below.

\begin{figure}[hbt]
	\centerline{
		\includegraphics[height=0.36\textwidth]		{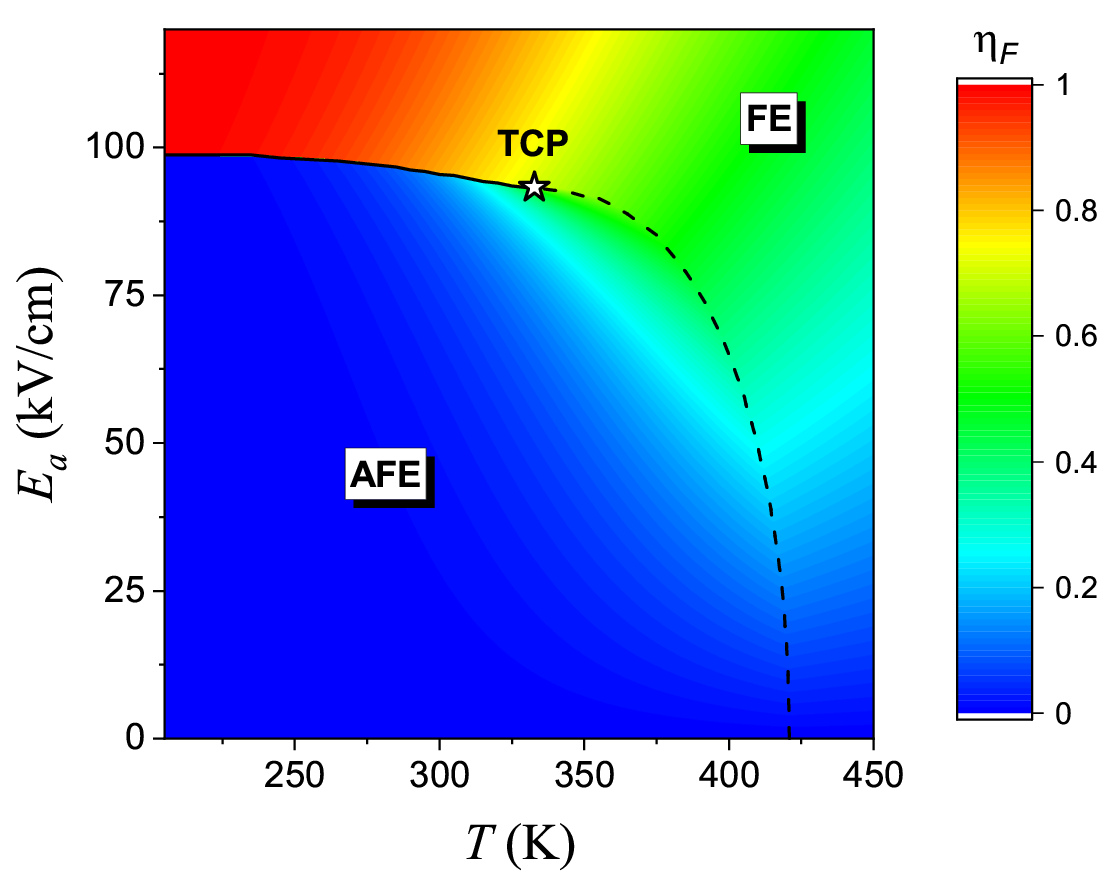}	\hspace{5ex}
		\includegraphics[height=0.34\textwidth]		{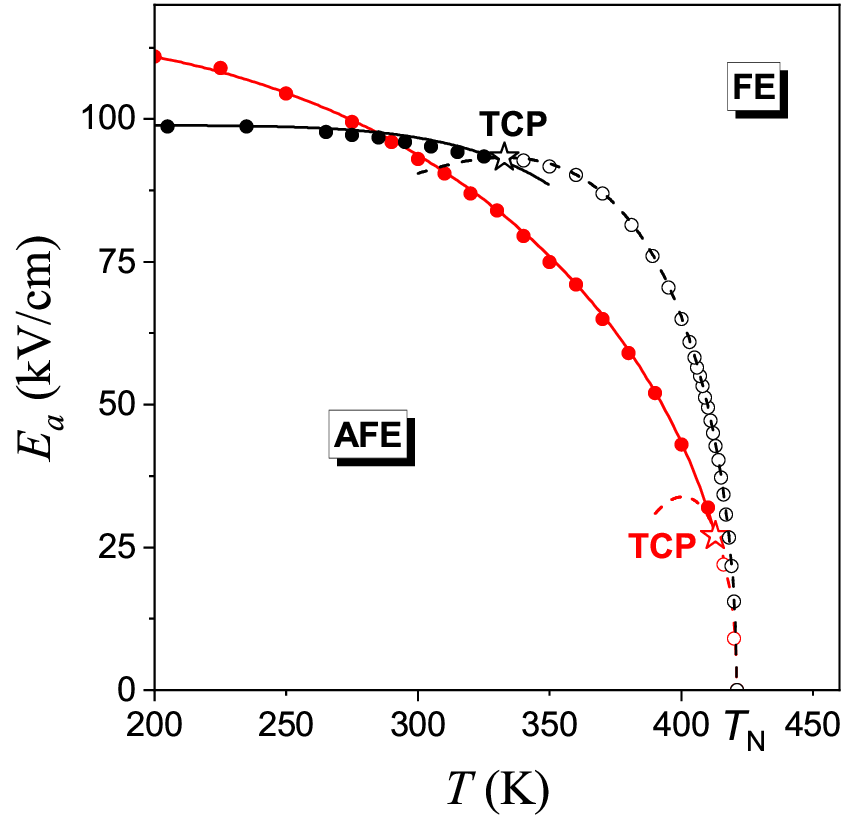}	
	}
	\caption{
		(left) The $T$-$E_a$ color contour plot of the FE order parameter $\eta_F$ obtained within the TPCA. Solid and dashed lines: the first and second order phase transitions, respectively; \faStarO: the tricritical point $(T^*,E_a^*)$.
		(right)
		The temperature dependences of the switching field $E_{sw}$
		calculated within MFA \cite{Moina:2025} (red lines and symbols) and TPCA (black lines and symbols). Symbols: direct calculations ($\Large\circ$ and $\bullet$: the second and first order phase transitions, respectively; \faStarO: the tricritical point); solid lines: the approximations given by Eq.~(\ref{eswsat}) and dashed lines by (\ref{MPHTZ-esw}) and  (\ref{TPCA-esw}). 
		 } \label{MPHTZ-loglog}
\end{figure}

The $T$-$E_a$ phase diagram presented in fig.~\ref{MPHTZ-loglog} is topologically identical to that obtained in the MFA \cite{Moina:2025}: the lines of the first order transitions at low temperatures and second order transitions at higher temperatures meet at the tricritical point. Note that the mentioned earlier possible splitting of the tricritical point into a system of a critical end point and a bicritical end point is not observed. However,  preliminary calculations for a parent PHTZ crystal within the same model show that the splitting does occur at some other values of the parameters, in agreement with the earlier findings \cite{Bidaux:1967,Kincaid:1975} that in various Ising-type models it takes place only in certain domains of their parameters.

As seen in fig.~\ref{MPHTZ-loglog}, right, the most obvious difference, brought about by the application of TPCA at the chosen value of $w$,
is the shift of the tricritical point to much lower temperatures, from 413~K to 332~K, and into the saturation region. The temperature of the tricritical point given by Eq.~(\ref{TPCA-tri}) agrees with the results obtained numerically by direct minimization of the thermodynamic potential.    The approximate formula for the switching field $E_{sw}$ as a function of temperature above $T^*$, Eq.~(\ref{TPCA-esw}), provides a perfect description of the results of direct calculations over the entire temperature range between $T^*$ and $T_{\textrm N}$. No attempt has been made to obtain a similar formula for temperatures below $T^*$, but the MFA analog, Eq.~(\ref{eswsat}) gives a reasonable fit to the TPCA results in this temperature range. It is logical to assume that just like for the MFA, $E_{sw}$ for the first order phase transitions is determined by the value of the spontaneous order parameter $\eta_0$. Note that $E_{sw}$ given by the TPCA barely changes below 300~K, as it and $\eta_0$ are already almost saturated at this temperature (see also fig.~\ref{MPHTZ-pol-eps}). On the other hand, the saturation value of $E_{sw}$ given by the MFA is perceptibly higher, due to a different value of $J_{12}$ used in calculations, and is reached at much lower temperatures.

This difference has important implications for the estimates of the  stored and recoverable energy densities in MPHTZ, the primary characteristics of a system that potentially can be used for energy storage. Within the theory that considers only  the equilibrium states of the system, both these densities are estimated as the area $W=\int{E_adP_a}$ between the theoretical $P_a(E_a)$
curve and the polarization axis \cite{Moina:2025}, so $W$ is obviously temperature dependent. The maximal possible $W_{max}=P_a^{sat}E^{sw}_{sat}$ is obtained in a fully ordered saturated state, when there is no significant increase of polarization below or above the switching, and the switching is just polarization flipping in one of the sublattices.

Due to the slightly smaller saturation polarization $P_a^{sat}=2\mu_a/v=10.71~\mu$C/cm$^2$ and due to the perceptibly smaller saturation value of the switching field $E^{sw}_{sat}=-J_{12}/(2\mu_a)=98.9$~kV/cm obtained within the TPCA, as compared to $12.7~\mu$C/cm$^2$ and 114.9~kV/cm obtained within the MFA, the prediction for $W_{max}=-J_{12}/v=1.06$~J/cm$^3$ for MPHTZ is significantly lower than $1.46$~J/cm$^3$ given by MFA \cite{Moina:2025}. 
This value of $W_{max}$ is very close to the experimental room temperature stored energy density 1.044~J/cm$^3$ \cite{Horiuchi:2023},  again reflecting the fact that the system is predicted to be already almost saturated at 300~K.

\section{Concluding remarks}

We propose a more sophisticated version of our earlier pseudospin model \cite{Moina:2025}, used for description of spontaneous ordering and polarization switching in 5-(4-methylphenyl)-1\textit{H}-tetrazole, a novel H-bonded AFE crystal of the phenyltetrazole family. Here the  short-range configurational and long-range parts of the intrasublattice interactions are separated and each treated in most suitable for them approximations: the two-particle cluster and the mean field approximations, respectively.

The best fit to the experimental $P_a(E_a)$ dependence of MPHTZ is obtained if most
of the intrasublattice interactions of the model are attributed to the short-range correlations
between the nearest neighbours along the same chain. The remaining intrasublattice mean field $J_{11}$ is small and comparable to the intersublattice one $J_{12}$. It means that in the present approach the predominant interactions  in the model are taken into account exactly, as the TPCA is known to be exact for a one-dimensional system. Consequently, the agreement with the said  experimental points  $P_a(E_a)$ is essentially better than provided by the MFA. The cost of this improvement is one additional free parameter in the model.

The other differences brought about by the TPCA include, in particular, a distinctively slower decrease of the dielectric permittivity than MFA at moving away from $T_{\rm N}$ both in the AFE and in paraelectric phases. Saturation of the spontaneous order parameter is expected to be reached already at room temperature. The tricritical point, the existence of which is predicted both by the TPCA and  MFA, is shifted from the immediate vicinity of the transition point to the saturation region.

The major remarks made in our previous paper \cite{Moina:2025} are still valid: 
the available experimental data are not sufficient to make definite conclusions about the adequacy of the developed approach. First, the obtained spontaneous and field-induced behavior of the model (the second order phase transition, the temperature  dependence of the order parameter and permittivity, the $T$-$E$ phase diagram with a tricritical point) must be confirmed experimentally.
Second, though the number of the used free parameters is minimal, there is still a considerable uncertainty in their values, caused by the severe lack of experimental data to base the fitting on. The parameters were chosen, in fact, based on a single available experimental curve of $P_a(E_a)$ at 300~K and on a transition temperature value,  set  arbitrarily just above the experimentally confirmed \cite{Horiuchi:2023} stability range of the ordered phase. The DFT calculations \cite{Horiuchi:2023} gave a reasonable estimate of the parameter $J_{12}$; similar calculations might be helpful to determine $J_{11}$ and $w$ as well.
Nevertheless, measurements of the temperature dependence of the dielectric permittivity of MPHTZ, polarization switching at different temperatures, eventual of the temperature and order of the phase transition to the paraelectric phase are absolutely necessary in order to test the model validity and ascertain the values of the free parameters. Changing of the switching character from the first to the second order transition (disappearance of the hysteresis in the $P(E)$ dependence) with increasing temperature would be particularly useful as a marker of the tricritical point existence and an argument in favour of the model.

\ukrainianpart

\title{Перемикання поляризації в антисегнетоелектричному кристалі метилфенілтетразолу: наближення двочастинкового кластера}
\author{А. П. Моїна\refaddr{label1}}
\addresses{
	\addr{label1} Інститут фізики конденсованих систем НАН України ім. І. Юхновського, 79011, вул. Свєнціцького, 1. Львів, Україна
}
%
%
%

\makeukrtitle

\begin{abstract}
	\tolerance=3000%
Для короткосяжних взаємодій у псевдоспіновій моделі, запропонованій раніше для опису спонтанного впорядкування та перемикання поляризації в новітньому  антисегнетоелектричному кристалі метилфенілтетразолу, застосовано наближення двочастинкового кластера. Проведено детальне порівняння отриманих аналітичних та числових результатів з результатами попередніх досліджень, здійснених в наближенні середнього поля. Показано, що топологія фазової діаграми $T$-$E_a$ залишається незмінною та типовою для Ізінг-подібних антисегнетоелектричних систем. Показано, що найкраще узгодження з наявними експериментальними даними досягається, якщо 
внутрішньопідґраткові взаємодії створюються переважно короткосяжними кореляціями
між найближчими сусідами. 
	\keywords 
	фенилтетразол, антисегнетоелектрик, електричне поле, перемикання, короткодія, водневий зв'язок
	
\end{abstract}

\end{document}